\documentclass[aps,pre,onecolumn]{revtex4-2}
\usepackage{amssymb}
\usepackage{eurosym}
\usepackage{epsfig}
\usepackage[english]{babel}
\usepackage{amsmath,gensymb,amssymb}
\usepackage{xcolor}
\usepackage{times}

\begin{document}
	
	\title{Simulation of capillary wave kinetics in a turbulent state}
	\author{E.A. Kochurin}
	\email{kochurin@iep.uran.ru}
	\affiliation{Skolkovo Institute of Science and Technology, 121205, Moscow, Russia}
	\affiliation{Institute of Electrophysics, Ural Branch of RAS, 620016, Yekaterinburg,
		Russia}
	\author{A.O. Korotkevich}
	\affiliation{Skolkovo Institute of Science and Technology, 121205, Moscow, Russia}
	\affiliation{Landau Institute for Theoretical Physics, RAS, Chernogolovka, 142432, Moscow
		region, Russia}
	\date{\today}

		
	\begin{abstract}
		
This work numerically investigates the kinetics of nonlinear capillary waves in the turbulent regime of motion. Despite the significant advances in the theory of weak turbulence, direct verification of kinetic equations remains an open problem for most systems. This is due, on the one hand, to the incompatibility of existing approaches (for example, the Resio–Tracy algorithm and its modifications, which use uneven logarithmic frequency grids) with the uniform grids of wave vectors used in direct numerical modeling, and, on the other hand, to the influence of the discreteness of the step in wavenumbers $\Delta k$ (finite‑size effects). The paper presents and verifies a new numerical algorithm for solving the kinetic equation for capillary waves propagating on the two‑dimensional surface of a three‑dimensional fluid, which uses a uniform lattice of wave vectors with an arbitrary step $\Delta k$ in each direction. The algorithm is based on the calculation of the collision integral directly on the resonant interaction curve. Time integration is performed using the Runge–Kutta–Fehlberg method of 4/5 order with an adaptive time step and splitting by physical processes (dissipation and pumping of energy). This approach allows for the calculation of anisotropic and non‑stationary distributions of wave action.
The developed algorithm reproduces the theoretical Zakharov–Filonenko spectrum with high accuracy, including the recently adjusted value of the Kolmogorov–Zakharov constant $C_0 = 6.97$ (the earlier estimate was 9.85), obtained in the work by Pan~\&~Yue~(2017). This is the first independent confirmation of the adjusted value. The principal outcome of this study is the verification that the numerical solutions approach the exact solutions as the integration step $\Delta k$ tends to zero

	\end{abstract}
	
	\maketitle

	\section{Introduction}
	
The theory of weak wave turbulence, which describes statistically weakly nonlinear wave interactions in various media, was developed in the pioneering works of V.E. Zakharov and his co‑authors \cite{ZakharovPhD,ZF67,Zakh65,Zakh67,ZZ82,ZLF1992,Nazarenko2011}. This theory is based on a weakly nonlinear approximation, the effect of which over long timescales is described by resonant interactions: certain relationships between the frequencies and wave vectors of the interacting waves are preserved. In this case, the number of waves in an elementary interaction act is called the order of the resonant approximation. The cornerstone of the theory of weak turbulence is the so‑called kinetic equation, which describes the evolution of the quantity $n(\bf k)$ (wave action), which is the spectral density of the number of waves in the space of wave vectors $\bf k$ and has the meaning of a probability distribution function. Exact stationary solutions of Wave Kinetic Equations (WKEs) have been called Kolmogorov–Zakharov turbulence spectra, by analogy with the classical developed hydrodynamic turbulence \cite{ZLF1992}. The feasibility of Kolmogorov–Zakharov spectra for various systems, both experimentally and theoretically, has been the subject of a number of detailed studies \cite{PZ96,PZ,Pan1,Pan2,Pan3,Korot1,Korot2,Korot3,exp1,exp2}. 

One of the most important applications of the Weak Turbulence Theory (WTT) is the problem of describing the dynamics of wind waves. Modern tools for modeling the kinetics of oceanic and sea waves are based on the use of variants of the well‑known Hasselmann equation \cite{Hass1,Hass2}. For the Hasselmann equation, two types of exact stationary solutions have been found, corresponding to the direct energy cascade and the inverse wave action cascade \cite{Zakh67,ZZ82}. One of the most widely known numerical methods for solving the Hasselmann equation is the Resio–Tracy algorithm \cite{Resio,Resio2} and its modern modifications \cite{WRT,Geog1,Geog2,Geog3}. The algorithm is based on calculating the collision integral on the resonance curve of four‑wave interaction. The numerical scheme uses a logarithmic grid in frequency $\omega$ and a uniform polar grid in angle in Fourier space.
This approach to grid construction, on the one hand, allows for calculations over a wide frequency range, and on the other hand, it makes direct comparison with the results of direct numerical modeling based on Fast Fourier Transform (FFT) algorithms difficult. The reason is that FFT algorithms use a uniform rectangular lattice of wave vectors. Thus, the question of direct verification of the Hasselmann kinetic equation remains open to this day.

The dynamic equations for capillary and gravitational waves on the surface of a liquid in the weakly nonlinear approximation differ only in the linear term corresponding to the dispersion law. However, the physics in these systems differs significantly. 
The resonant interactions are of three‑wave type (decay law) for capillary waves and of four‑wave type for gravity waves, which necessitates accounting for both the first nonlinear order and the next higher order.
Nevertheless, verifying the WKE for capillary waves is a logical step towards verifying the extremely important case of the Hasselmann kinetic equation for gravitational waves. The “Gold Standard” in verifying the kinetic wave equation is comparison with direct numerical simulation within the framework of dynamic equations~\cite{KorotkevichCoPRL2022}. The standard approach for dynamic equations is the use of pseudospectral codes based on the FFT, which uses a uniform grid of wave vectors. At the same time, one of the most significant approximations in deriving WKEs is the assumption of a continuous distribution of wave vectors of interacting waves. It is clear that any real physical system or even a computational model has a finite step in the wavenumber $\Delta k$. Finite-size effects were first observed in direct numerical simulations of capillary turbulence in the works \cite{PZ96,PZ}. At low wave amplitudes, finite-size effects hindered the development of a direct energy cascade and the formation of the Kolmogorov-Zakharov spectrum. The reason for this is the absence of exact wave resonances on a discrete grid of wave vectors in the case of capillary waves with the corresponding dispersion law. It is important to note that finite size effects can significantly influence the evolution of the turbulence spectra of gravitational waves (when capillary effects are not taken into account) \cite{Korot4,Korot5}. In this case, the spectral indices observed in direct numerical simulations may deviate significantly from the exact Kolmogorov-Zakharov values. Thus, the question of the limiting transition to an infinite domain, corresponding to the case $\Delta k \to 0$, is one of the central issues in modern physics of wave turbulence.	
	
The aim of this work is to develop a numerical algorithm for solving the WKE on a uniform grid of wave vectors, using surface capillary waves as an example. The mathematical model will be based on calculating the collision integral directly on the resonant interaction curve. Despite the rather long history of research on capillary turbulence, the problem has not yet been fully solved. In the work \cite{Pan1}, the concept of the so-called Quasi-resonant Kinetic Equation (QKE) was proposed. The QKE model is based on calculating the collision integral at the nodes of an integer grid, where the conditions for wave resonances are not satisfied exactly, but approximately. The work \cite{DK09} used the so-called diffusion approximation, in which only nonlocal short-to-long interactions are taken into account. With this approach, the calculation of the collision integral is significantly simplified. 
Pioneering numerical works on WKEs were performed in the 1970s–1980s (see \cite{kin10,kin11} for representative examples).
These works studied waves propagating without dispersion, i.e., sound waves. For such waves, the resonance surfaces are simply straight lines (rays) in Fourier space. For this reason, the calculation of the kinetic equation for sound waves is significantly simpler than for waves with dispersion, since the calculation of the collision integral reduces to simple summation. In a recent paper \cite{kin12}, this algorithm was generalized for magnetosonic waves for the first time.
Overall, interest in developing new numerical algorithms for solving kinetic equations is currently only growing; see, for example, \cite{kin1,kin2,kin3,kin4,kin5,kin6,kin7,kin8,kin9}. All these works study either other physical processes (Bose-Einstein gas turbulence) or examine isotropic distributions of wave action.  It is also worth mentioning a recent study \cite{kin_new} that proposes an algorithm for solving the kinetic equation on the resonance curve for capillary waves. The authors \cite{kin_new}  found agreement with the solution to the dynamic equations for capillary waves in the absence of pumping or damping of energy, i.e., the stationary turbulent state was not investigated.
Thus, the problem of developing a code convenient for direct verification of the numerical solution of the WKE for steady capillary turbulence remains unresolved.
This is precisely the issue addressed in this article.

The work is organized as follows. In the next Section II, we briefly describe the formalism of WTT and present the kinetic equation for capillary waves.
Section III describes in detail the numerical algorithm for solving the kinetic equation, including the calculation of the collision integral and time integration methods. Section IV presents the modeling of the WKE taking into account energy pumping and damping. This section also includes calculations with different grid spacing for the wave vectors $\Delta k$. Section~V analyzes the turbulence spectra and calculates the Kolmogorov-Zakharov constant. We show that the developed algorithm reproduces the exact value of the Kolmogorov-Zakharov constant $C_0$ with high accuracy. This is the first independent confirmation of the corrected value $C_0=6.97$ obtained in the work \cite{Pan1}. Section VI provides concluding remarks on the work.
	
\section{Kinetic equation for capillary waves}
In this paper, we study the turbulence of capillary waves propagating along the free two‑dimensional surface of a three‑dimensional fluid. The problem of capillary turbulence was first considered in Zakharov’s work~\cite{ZakharovPhD} and in his joint works with N. Filonenko~\cite{ZF67}, where the kinetic equation for capillary waves was derived for the first time and an exact stationary solution was obtained, corresponding to the direct (from large to small scales) turbulent energy cascade. Since then, this solution has been the subject of many theoretical and experimental studies, see, for example, the review \cite{Galt}. The model of capillary wave turbulence is based on the primordial equations of the motion of an ideal incompressible fluid with a free surface. The fluid flow is assumed to be potential, i.e., the fluid velocity at each point is given by the equation $\mathbf{v}=\nabla\Phi$, where $\Phi=\Phi(x,y,z;t)$ is the velocity potential. In this work, we will not present the original equations, since the formalism of the WTT and the derivation of the kinetic equation can be found in well‑known works \cite{ZakharovPhD,ZLF1992,Nazarenko2011,Pan_PHD,Galt}. The main physical variables in the problem are the shape of the fluid surface $z=\eta(x,y;t)$ and the value of the velocity potential at the fluid boundary $\psi(x,y)=\Phi(x,y,z;t)|_{z=\eta(x,y;t)}$. Here, we have introduced a Cartesian coordinate system $\{x,y,z\}$ so that the undisturbed state of the fluid surface coincides with the plane $z=0$. Using an expansion in terms of a small parameter, which is the average slope of the fluid boundary $\mu=\sqrt{\left<|\nabla \eta|^2\right>}\ll1$, the original equations and boundary conditions on the surface are reduced to a pair of Hamiltonian equations~\cite{ZF67} directly for $\eta$ and $\psi$. It is natural to introduce the complex normal variables:
\begin{equation}\label{avar}
	a_{\bf{k}}=\sqrt{\frac{\omega_k}{2k}}\eta_{\bf k}+i\sqrt{\frac{k}{2\omega_k}}\psi_{\bf k},
\end{equation}
where $\eta_{\bf k}$ and $\psi_{\bf k}$ are the Fourier transforms of the functions $\eta$ and $\psi$, respectively (we use the symmetric form of the Fourier transform). The representation of the wave field in these variables is nothing more than an expansion in plane waves. The wave vector and frequency in (\ref{avar}) are related by the dispersion law for linear capillary waves:
\begin{equation}\label{disp}
	\omega_k=\sqrt{\sigma/\rho k^{3}},\qquad k=|{\bf k}|=\sqrt{k_x^2+k_y^2},
\end{equation}
where $\sigma$ is the coefficient of surface tension, and $\rho$ is the density of the liquid.
For further analysis, it is convenient to move to dimensionless variables. 
We chose a characteristic wavenumber $k_0=2\pi/\lambda_0$, larger than gravity-capillary crossover $k_{gc}=(\rho g/\sigma)^{1/2}$. For air-water interface, $\lambda_{gc}=2\pi/k_{gc}=1.7$~cm. The time scale $t_0$ can be found from (\ref{disp}): $t_0=2\pi/\omega_0=(\lambda_0^3\rho/2\pi\sigma)^{1/2}$. For deep water, the characteristic quantities can be estimated as $\lambda_0\approx1$ cm and $t_0\approx0.05$ s. The quantities $t_0$ and  $\lambda_0$ will serve as units of measurement for time and length, respectively.
In the new non-dimensional units, the dispersion relation (\ref{disp}) takes the form: $\omega_k=k^{3/2}$. 

The main quantity used in the derivation of the kinetic equation is the pair correlator $n_{\bf k}$ (wave action):
\begin{equation*}
	\left<a_{\bf k}a_{{\bf k}'}^*\right>=n_{\bf k}\delta({\bf k}-{\bf k}'),
\end{equation*}
where the angle brackets denote ensemble averaging, and $\delta({\bf k}-{\bf k}')$ is the Dirac $\delta$-function. The most detailed and clear derivation of the kinetic equation for capillary waves can be found in the work \cite{Pan_PHD}. Here, we will omit the intermediate calculations and write down only the final result:
\begin{equation}\label{kin}
	n_t=St=I_1+I_2+I_3,
\end{equation}
where $St$ is the collision integral, consisting of three terms:
$$I_1=-4\pi\iint\left[V_{k k_1 k_2}^2\left(n_{{\bf k}}n_{{\bf k}_2}+n_{{\bf k}}n_{{\bf k}_1}-n_{{\bf k}_1}n_{{\bf k}_2}\right)\delta({\bf k}-{\bf k}_1-{\bf k}_2)\delta(\omega-\omega_1-\omega_2)\right]d{\bf k}_1 d{\bf k}_2,$$
$$I_2=4\pi\iint\left[V_{k_1 k k_2}^2\left(n_{{\bf k}_1} n_{{\bf k}_2}+n_{{\bf k}_1} n_{{\bf k}}-n_{{\bf k}}n_{{\bf k}_2}\right)\delta({\bf k}_1-{\bf k}-{\bf k}_2)\delta(\omega_1-\omega-\omega_2)\right]d{\bf k}_1 d{\bf k}_2,$$
$$I_3=4\pi\iint\left[V_{k_2 k k_1}^2\left(n_{{\bf k}_2} n_{{\bf k}_1}+n_{{\bf k}_2} n_{{\bf k}}-n_{{\bf k}}n_{{\bf k}_1}\right)\delta({\bf k}_2-{\bf k}-{\bf k}_1)\delta(\omega_2-\omega-\omega_1)\right]d{\bf k}_1 d{\bf k}_2.$$
Here, $V_{k k_1 k_2}$ is the matrix element of wave interaction:
\begin{equation*}
	V_{k k_1 k_2}=\frac{1}{8\pi \sqrt{2}}\left(\omega_{{\bf k}}\omega_{{\bf k}_1}\omega_{{\bf k}_2}\right)^{1/2}\left(\frac{L_{{\bf k}_1,{\bf k}_2}}{(k_1k_2)^{1/2}k}-\frac{L_{{\bf k},-{\bf k}_1}{}}{(kk_1)^{1/2}k_2}-\frac{L_{{\bf k},-{\bf k}_2}{}}{(kk_2)^{1/2}k_1}\right),
\end{equation*}
where $L_{{\bf k}_1,{\bf k}_2}=({\bf k}_1 \cdot{\bf k}_2)+k_1k_2$. Note that the integrals $I_2$ and $I_3$ must be equal to each other due to symmetry considerations when replacing ${\bf k}_1$ with ${\bf k}_2$. We use the equality $I_2=I_3$ as a test for the correctness of the collision integral calculation.

The exact stationary solution of the equation \eqref{kin} in the inertial interval (the range of scales without pumping and damping) in the isotropic case was first obtained in V.E. Zakharov’s dissertation and published in the work~\cite{ZF67} under the assumption that the collision integral is equal to zero, i.e., $St = 0$. It can be written in the form
\begin{equation}\label{KZ}n({\bf k})=2\pi C_0 P^{1/2}k^{-\alpha_0},\end{equation}
where $C_0$ is the Kolmogorov–Zakharov constant, $P$ is the energy dissipation rate per unit area, and $\alpha_0=17/4$ is the turbulence spectrum exponent. The solution \eqref{KZ} is known as the Zakharov–Filonenko spectrum, which is a special case of the Kolmogorov–Zakharov spectrum for capillary waves \cite{ZLF1992,Nazarenko2011}.
It is important to note that the first analytical estimate of the constant $C_0$ in \eqref{KZ} was obtained in \cite{PZ} and yielded a value of 9.85. This value was later corrected by Pan and Yue \cite{Pan1}, who obtained $C_0 = 6.97$ after accounting for a previously missed factor of $1/\sqrt{2}$.
In the same work, the estimate of 6.97 was approximately confirmed based on the so-called Quasi-Resonant Kinetic Equation (QKE), and later within the framework of dynamic equations~\cite{Pan1}. The QKE concept is based on the numerical solution of the kinetic equation (\ref{kin}) not exactly on the resonance curve, but only at the nodes of an integer grid of wave vectors. This approach assumes the presence of a frequency broadening effect, which leads to the emergence of so‑called quasi‑resonant interactions (the resonance conditions are approximately satisfied). The aim of this work is to develop and verify an algorithm that is closer to the kinetic equation~\eqref{kin}. The computational code will be based on the calculation of the integrals $I_1$, $I_2$, and $I_3$ directly on the resonance interaction curve. It will be demonstrated that this computational approach allows for a high‑precision reproduction of the Zakharov–Filonenko spectrum \eqref{KZ} with the value of the constant $C_0=6.97$ obtained in the work \cite{Pan1}.

\section{Description of the algorithm}
	
\subsection{Calculation of the collision integral}
We describe in detail the algorithm developed for solving the kinetic equation (\ref{kin}). A brief outline of the algorithm was provided in our recent paper \cite{Koch_kin}, where anisotropic distributions of wave action in a freely decaying turbulent state were demonstrated.
To calculate the right-hand side of (\ref{kin}), we will use a uniform square grid of wave vectors with a total number of harmonics of $N^2$. The algorithm is designed such that the integration step over the wave vectors $\Delta k$ can be chosen arbitrarily. The components of the wave vector ${\bf k}=\{k_x,k_y\}$ are in the range $[-\Delta k N/2,\Delta k N/2)$.
The choice of a uniform square grid of wave vectors is also due to the fact that the results of calculating the kinetic equation (\ref{kin}) can be directly compared with the results of direct numerical modeling of capillary turbulence based on the original dynamic equations of fluid motion. When modeling dynamic equations, the use of a uniform grid is dictated by the application of fast Fourier transform algorithms, for which the step in $k$ is necessarily fixed.
    
The collision integral in (\ref{kin}) must be calculated on a resonance curve defined by the conditions of three-wave resonant interaction. To construct such a curve, it is necessary to numerically solve a system of nonlinear algebraic equations. We present in detail the algorithm for constructing a resonance curve using the first integral in (\ref{kin}) as an example. The procedure for finding the integrals $I_2$ and $I_3$ is qualitatively the same.
To calculate $I_1$, it is necessary to find the range of wavenumbers that are the solutions to the system of equations
\begin{equation}\label{res}
	{\bf k}={\bf k}_1+{\bf k}_2, \qquad \omega=\omega_1+\omega_2.
\end{equation}
These conditions are equivalent to multiplying two delta functions in the integral $I_1$.
The system (\ref{res}) must be solved for each fixed ${\bf k}$ with respect to ${\bf k}_1$ (the vector ${\bf k}_2$ is eliminated from the equations by the substitution ${\bf k}_2={\bf k}-{\bf k}_1$). Taking into account (\ref{disp}), the system (\ref{res}) reduces to a nonlinear algebraic equation for the components of the vector ${\bf k}_1$
\begin{equation}\label{k1}
	(k_x^2+k_y^2)^{3/4}-(k_{1x}^2+k_{1y}^2)^{3/4}-\left((k_x-k_{1x})^2+(k_y-k_{1y})^2\right)^{3/4}=0.
\end{equation}

\begin{figure}[t]
	\centering
	
	\begin{minipage}{0.3\textwidth}
		\centering
		\includegraphics[width=\linewidth]{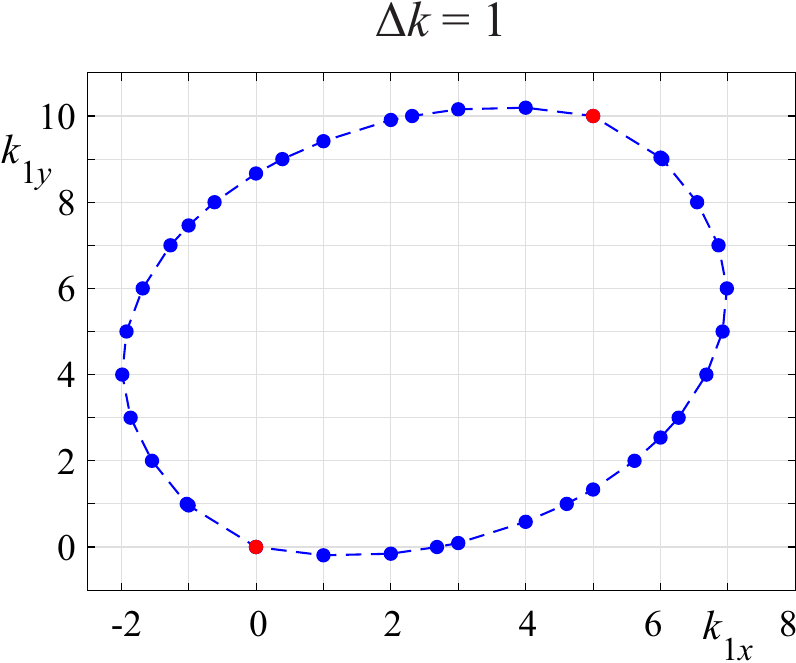}
		
	\end{minipage}
	\hfill
	\begin{minipage}{0.3\textwidth}
		\centering
		\includegraphics[width=\linewidth]{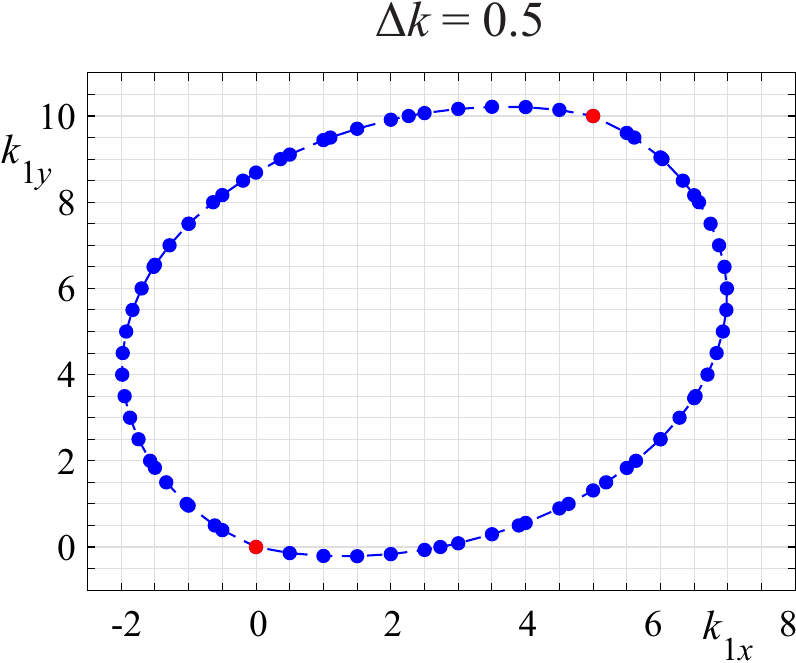}
	\end{minipage}
	\hfill
	\begin{minipage}{0.3\textwidth}
		\centering
		\includegraphics[width=\linewidth]{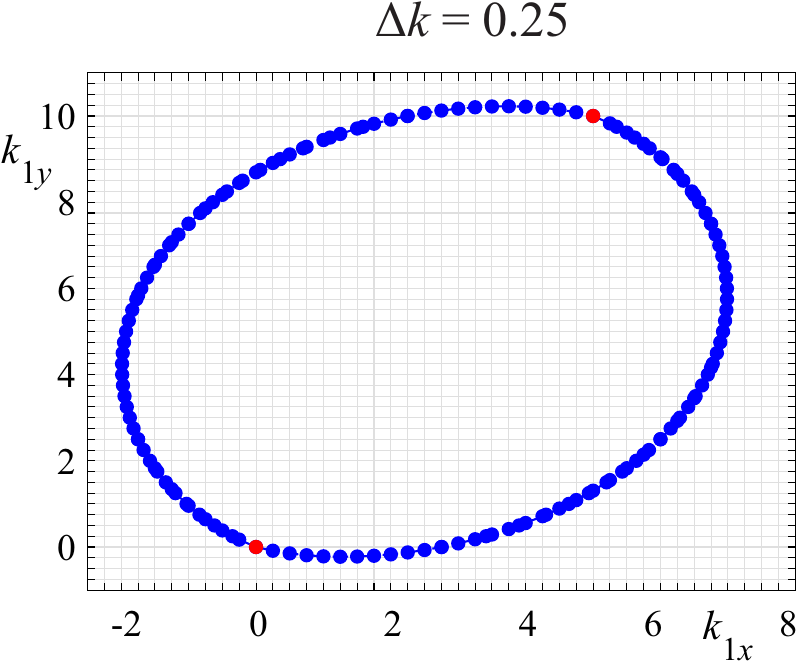}
	\end{minipage}
	\caption{The resonance curve (\ref{k1}) for ${\bf k}=\{5,10\}$ on a uniform grid with different step sizes $\Delta k=1$, $\Delta k=0.5$, and $\Delta k=0.25$. The red dots represent the trivial solutions $\{0,0\}$ and $\{5,10\}$. The blue dashed line corresponds to the integration region in the integral $I_1$.}
	\label{fig1}
\end{figure}

The numerical solution to this system will be based on the widely used Marching Squares method, which allows one to construct isolines in two‑dimensional space, see, for example, \cite{book_surf}. An example of the solution to system (\ref{k1}) is shown in Figure~\ref{fig1} for a fixed ${\bf k}=\{5,10\}$ and for various grid spacing values: $\Delta k=1$, $\Delta k=0.5$, and $\Delta k=0.25$. Each point in the figure corresponds to a solution of system (\ref{res}). It should be noted that as the integration step $\Delta k$ decreases, not only does the density of the grid in $k$ increase, but the number of solutions found on the resonance curve also increases. For the smallest step $\Delta k=0.25$, the resonance curve is very densely covered with discrete solutions of equation (\ref{k1}). Let us consider in more detail the resonance curve constructed for a unit step $\Delta k=1$. It can be observed that the obtained solutions are not located at the grid nodes, with the exception of trivial solutions (red dots), which do not contribute to the wave evolution, since the corresponding matrix element becomes zero. The quantity $n({\bf k})$ is defined only at the grid nodes along ${\bf k}$. To accurately calculate the integral $I_1$, it is necessary to determine the values of $n({\bf k})$ on the resonance curve. For this purpose, a linear interpolation procedure can be used. It can be observed that each solution in the figure corresponds to an integer value of $k_{1x}$ or $k_{1y}$. This significantly simplifies the interpolation, as we can only interpolate with a straight line, not with a plane. Integration over the region shown by the blue dashed line in Figure~\ref{fig1} is performed using the trapezoidal method with an uneven step. The integration step is calculated using the formula for the distance between two adjacent points. The same procedure is carried out for the integrals $I_2$ and $I_3$ for each fixed value of ${\bf k}$. The algorithm is designed so that at the beginning of the program execution, all possible resonance curves are calculated and stored in the RAM. To optimize the code, the values of the matrix elements $V_{k k_1 k_2}$ are also stored in the RAM. This approach significantly speeds up the calculation, but it has fairly high requirements for computational resources.

\begin{figure}[t]
		\centering
		
		\begin{minipage}{0.3\textwidth}
			\centering
			\includegraphics[width=\linewidth]{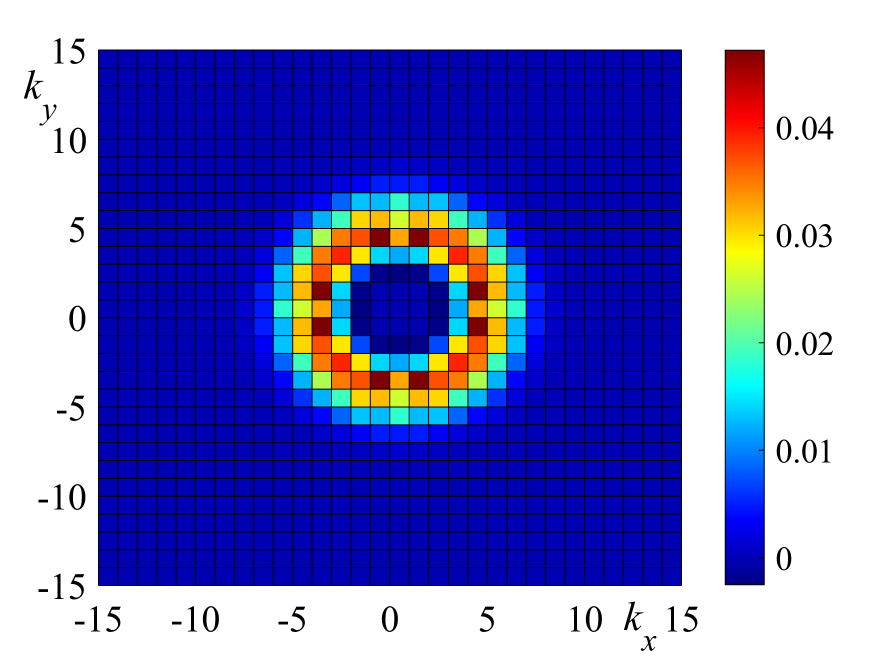}
			
		\end{minipage}
		\hfill
		\begin{minipage}{0.3\textwidth}
			\centering
			\includegraphics[width=\linewidth]{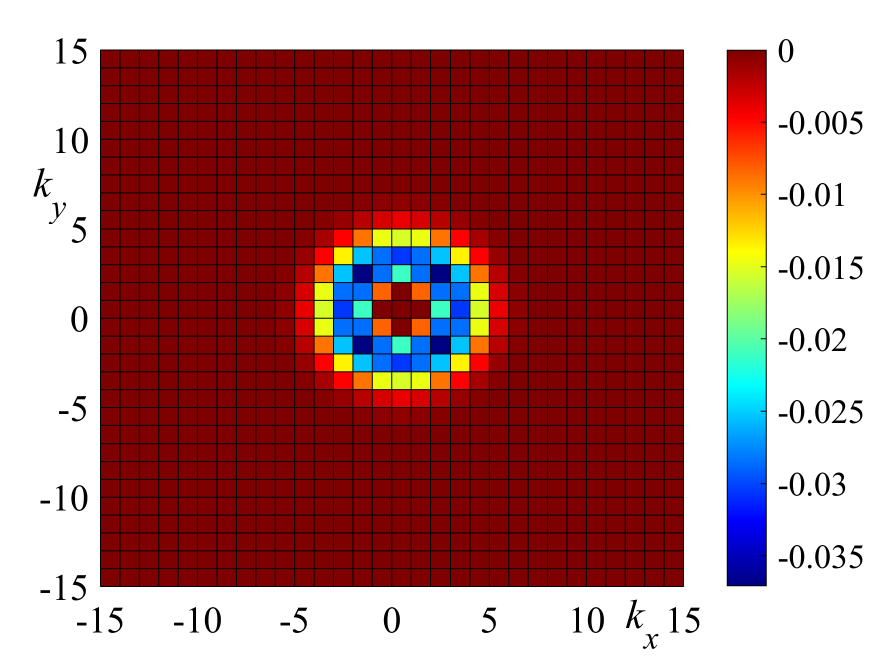}
		\end{minipage}
		\hfill
		\begin{minipage}{0.3\textwidth}
			\centering
			\includegraphics[width=\linewidth]{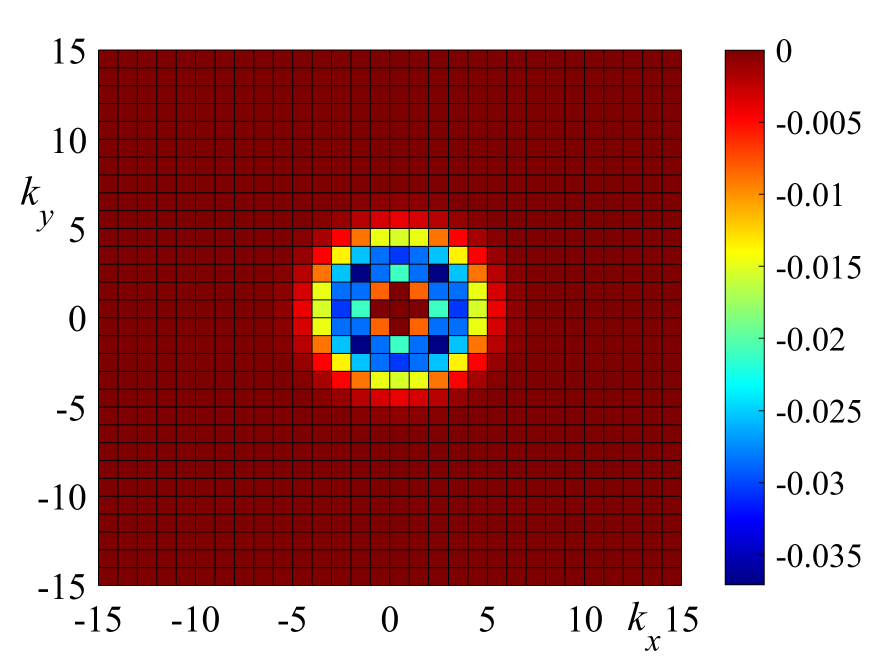}
		\end{minipage}
		\caption{The integrals $I_1$, $I_2$, and $I_3$ for the distribution (\ref{IC}), calculated for a step $\Delta k = 1$.}
		\label{fig2}
	\end{figure}

\begin{figure}[h]
		\includegraphics[width=.5\linewidth]{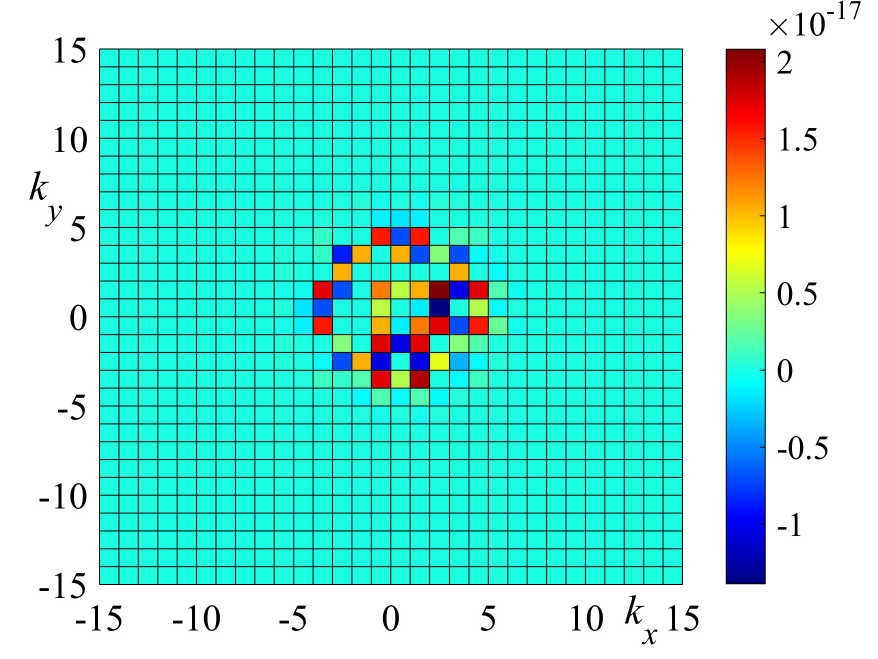}
		\caption{The difference in the calculated integrals $I_2 - I_3$.}
		\label{fig3}
	\end{figure}

It is interesting to consider the explicit form of the integrals on the right-hand side of (\ref{kin}) for a specific form of the quantity $n({\bf k})$. Let us consider the distribution of the wave action in the form of a function localized in $k$ space:
\begin{equation}\label{IC}
	n({\bf k})=\exp(-[k_x^2+k_y^2]/5),
\end{equation}
i.e., the same as in the work \cite{Pan1}, which considered the so-called quasi-resonant kinetic equation for capillary waves. Let us first specify a unit step in the wave vectors: $\Delta k=1$. Figure~\ref{fig2} shows the calculated integrals $I_1$, $I_2$, and $I_3$. It can be seen that the obtained distributions are sufficiently isotropic. As expected, the integrals $I_2$ and $I_3$ practically coincide. Figure~\ref{fig3} shows the difference between the calculated integrals $I_2$ and $I_3$. As can be seen, the value $|I_2-I_3|\propto 10^{-17}$ is very small, i.e., the accuracy of calculating the integrals in (\ref{kin}) is close to the computational accuracy of double-precision numbers.

\begin{figure}[h]
		\includegraphics[width=.5\linewidth]{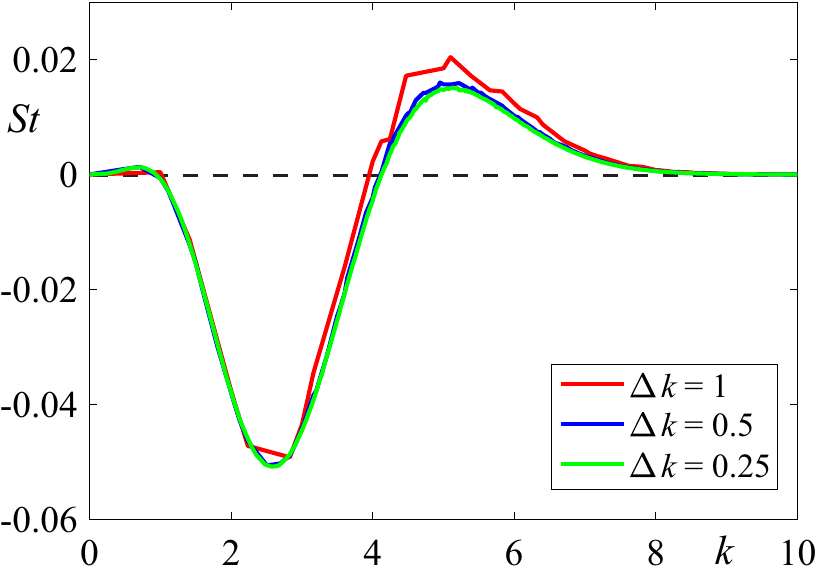}
		\caption{The calculated collision integral for the distribution (\ref{IC}) for various step values $\Delta k=1,\,0.5$ and 0.25.}
		\label{fig4}
	\end{figure}

Despite the fact that the algorithm finds a numerical solution for $n({\bf k})$ directly on the resonance curve, finite-size effects can still play a role when the grid step is large, since equation (\ref{kin}) was derived in the limit $\Delta k\to0$. Thus, it is very important to understand what behavior the numerical solution demonstrates as the integration step $\Delta k$ is reduced. To this end, Figure~\ref{fig4} shows the calculated collision integral for the wave action (\ref{IC}), averaged over the angle in Fourier space, for several values of the integration step: $\Delta k=1$, $\Delta k=0.5$ and $\Delta k=0.25$. It is evident that as the grid step decreases, the calculated collision integral acquires a smoothed shape, and with further reduction of $\Delta k$, the shape of $St$ remains virtually unchanged. Thus, as the grid spacing is reduced, the algorithm indeed demonstrates rapid convergence. This fact is essential, as it establishes the applicability of the kinetic equation (\ref{kin}) to realistic models, in which finite-size effects are, as a rule, not eliminable.

	\subsection{Time integration}
	
For numerical time integration, the Runge–Kutta–Fehlberg method of 4/5 order with an adaptive time step is chosen. When using this approach, the values $n_{i+1}^{(4)}$ and $n_{i+1}^{(5)}$ are calculated; they are estimates for $n_{i+1}$ (where $i$ corresponds to the time step) based on the 4th‑ and 5th‑order accuracy methods, respectively. A detailed description of the method is given in \cite{nbook}. At each integration step, the relative computational error can be estimated as $e_{i+1}=|n_{i+1}^{(5)}- n_{i+1}^{(4)}|/|n_{i+1}^{(5)}|$. If the error $e_{i+1}$ exceeds a certain predetermined value $\epsilon$ (in this work, we set $\epsilon=10^{-8}$), the time integration step is adjusted according to the following formula
	\begin{equation}\label{dt}
		dt^*=0.8\left[\epsilon/\mbox{max}(e_{i+1})\right]^{1/6}dt,
	\end{equation}
where $dt^*$ is the new time step. If the computational error, on the contrary, is too small, then the time step can be increased. In the developed algorithm, this possibility is implemented in such a way that if $\epsilon/\mbox{max}(e_{i+1})>10^3$, the step is adjusted again according to formula (\ref{dt}). It should also be noted that at each time integration step, a low‑pass filter is applied, i.e., the amplitudes of higher harmonics with wavenumbers $k>k_m$ are set to zero (the value of $k_m$ was chosen as $k_m=N/2$). This is done to minimize the error that arises due to incorrect calculation of resonance curves in the corners of the computational domain.

\section{Kinetic equation with energy pumping and damping: Kolmogorov–Zakharov spectrum}
	
To model the stationary turbulence of capillary waves, it is necessary to add additional terms responsible for the pumping and dissipation of energy to the kinetic equation (\ref{kin}). Let us rewrite the kinetic equation (\ref{kin}) in the form
\begin{equation}\label{kin2}
	n_t({\bf k})=I_1+2I_2+F_p({\bf k})-\gamma_k n({\bf k}),
\end{equation}
where we took into account that $I_3=I_2$ and introduced the viscosity operator $\gamma_k=\gamma_0(k-k_d)^2$ for $k>k_d$ and $\gamma_k=0$ for $k\leq k_d$. The pumping function $F_p({\bf k})$, localized at large scales, is defined as follows:
\begin{equation*}
	F_p({\bf k})=F_0\exp(-[k-k_0]^2/4),
\end{equation*}
where $F_0$ is the pumping amplitude achieved at the wavenumber $k_0$.

It should be noted an important feature of the developed numerical scheme for solving equation (\ref{kin2}). The calculation of the additional terms in (\ref{kin2}) is performed at the end of each time step:
\begin{equation}\label{split}
	n_{i+1}({\bf k})=\tilde n_{i+1}({\bf k})\exp(-\gamma_k dt)+F_p({\bf k})dt,
\end{equation}
where $\tilde n_{i+1}({\bf k})$ is the numerical solution obtained in the absence of pumping and dissipation of energy. In fact, by using expression (\ref{split}), we apply the splitting method by physical processes. This approach significantly speeds up the calculation, since no additional constraints from dissipative effects are imposed on the time step $dt$.

Let us present the results of modeling the evolution of wave kinetics, taking into account energy pumping and dissipation. The calculations were carried out in the wavenumber interval $[-50,50)$ for three series of calculations with different integration steps: $\Delta k=1$, $\Delta k=0.5$ and $\Delta k=0.25$ with the corresponding resolution $N^2=100^2$, $N^2=200^2$ and $N^2=400^2$. The remaining parameters of the problem were chosen to be the same for all three series of calculations: $F_0=10^{-4}$, $k_0=3$, $k_d=40$, $\gamma_0=1$. The time integration interval was chosen to be $T=500$ for all series of calculations.
	
\begin{figure}[h]
	\centering
	
	\begin{minipage}{0.475\textwidth}
		\centering
		\includegraphics[width=\linewidth]{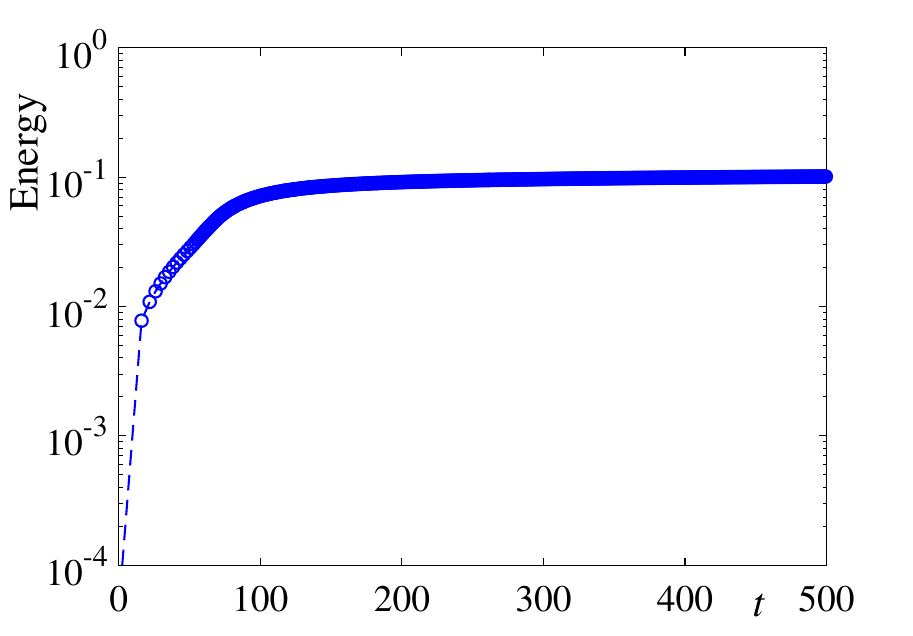}
		
	\end{minipage}
	\hfill
	\begin{minipage}{0.475\textwidth}
		\centering
		\includegraphics[width=\linewidth]{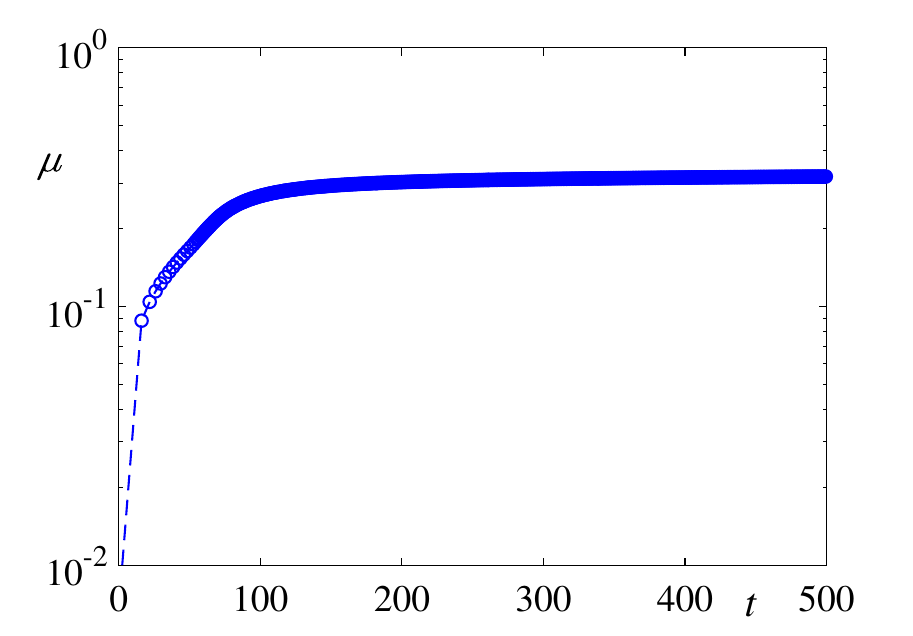}
	\end{minipage}
	
\caption{(a) The evolution of the total energy of the system $E$ and (b) the steepness of the waves $\mu$ within the framework of equation (\ref{kin2}).}
\label{fig6}
\end{figure}

Let us present in detail the results of the first series of calculations for the integration step $\Delta k=1$. We will discuss the results for smaller steps $\Delta k=0.5$ and $\Delta k=0.25$ separately. Figure~\ref{fig6}~(a) shows the evolution of the total energy of the system, which is calculated using the formula:
\begin{equation}\label{energy}
	E=\frac{1}{4\pi^2}\int \omega_k n({\bf k})d{\bf k},
\end{equation}
where $\omega_k$ is determined from the dispersion law (\ref{disp}), and the integration is carried out over all wavenumbers. The figure shows that at the beginning of the calculation, the energy grows rapidly and reaches a steady state by time $t \approx 150$. In the steady state, the effects of pumping and dissipation completely compensate for each other. Of interest is the evolution of the average wave steepness:
\begin{equation}\label{mu}
	\mu=\left(\frac{1}{4\pi^2}\int k^{3/2} n({\bf k})d{\bf k}\right)^{1/2},
\end{equation}
presented in Figure~\ref{fig6}~(b). Here we see qualitatively the same behavior as in Figure~\ref{fig6}~(a). The average slope of the waves reaches a steady value of $\mu\approx 0.3$ at time $t\approx 150$. Note that for such a value, the condition of smallness of the boundary slope angles is satisfied: $\mu^2\ll 1$. Thus, we do not exceed the range of applicability of the kinetic equation (\ref{kin}).

\begin{figure}[h]
	\includegraphics[width=.5\linewidth]{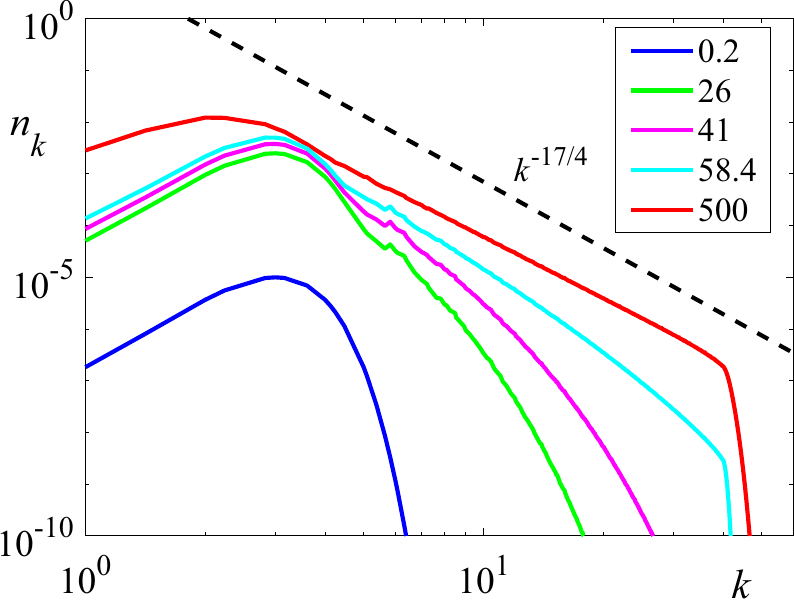}
	\caption{The quantity $n({\bf k})$ averaged over the angle in Fourier space is shown at successive time points: $t=0.2$, $t=26$, $t=41$, $t=58.4$ and $t=500$ for a step $\Delta k = 1$. The black dashed line shows the analytical Zakharov–Filonenko spectrum $k^{-17/4}$.}
	\label{fig7}
\end{figure}

The primary objective of this study is to examine how the numerical solution of equation (\ref{kin2}) behaves as a function of the wave action $n({\bf k},t)$. Figure~\ref{fig7} shows the evolution of the quantity $n({\bf k})$, averaged over the angle in Fourier space. It is observed that the wave action distribution quickly relaxes to a stationary state, exhibiting a power-law behavior within the inertial range. At time $t=500$, the spectrum exponent is very close to the value $-17/4$ (Zakharov–Filonenko analytical spectrum (\ref{KZ})). The inertial interval extended over at least one decade in wavenumber space. We omit the intermediate time points, as the corresponding curves are virtually indistinguishable

\begin{figure}[h]
	\centering
	
	\begin{minipage}{0.3\textwidth}
		\centering
		\includegraphics[width=\linewidth]{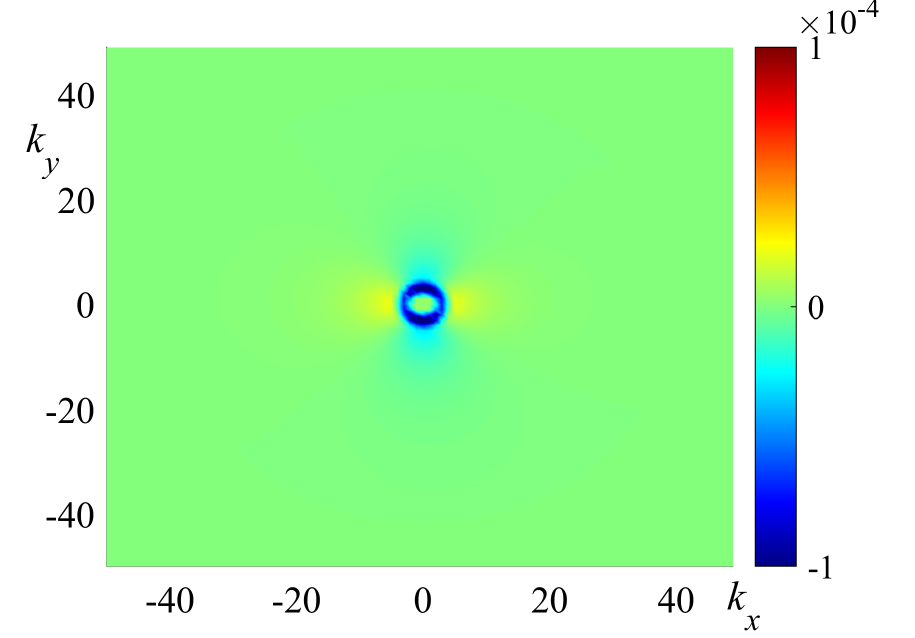}
		
	\end{minipage}
	\hfill
	\begin{minipage}{0.3\textwidth}
		\centering
		\includegraphics[width=\linewidth]{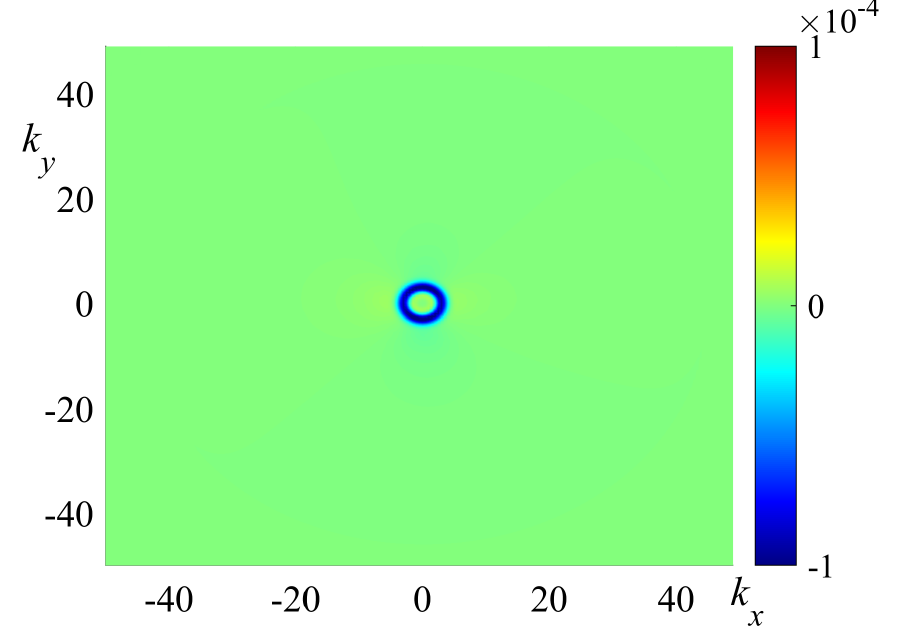}
	\end{minipage}
	\hfill
		\begin{minipage}{0.3\textwidth}
		\centering
		\includegraphics[width=\linewidth]{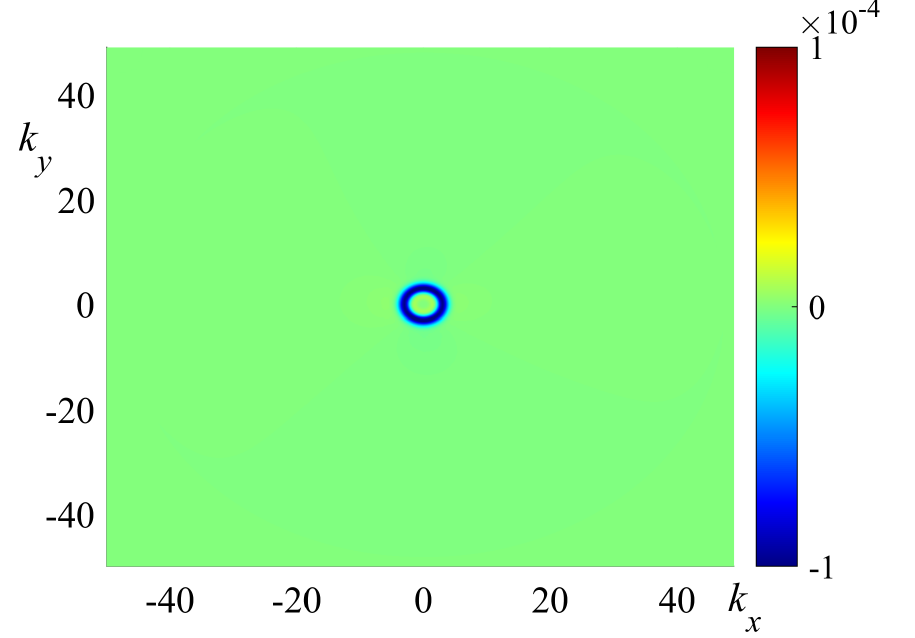}
	\end{minipage}
	\hfill

	\caption{The collision integral $St$ calculated for the wave action at time $t=500$ for different integration steps $\Delta k = 1$, $\Delta k = 0.5$, $\Delta k = 0.25$.}
	\label{fig8}
\end{figure}

\begin{figure}[h]
	\centering
	
	\begin{minipage}{0.475\textwidth}
		\centering
		\includegraphics[width=\linewidth]{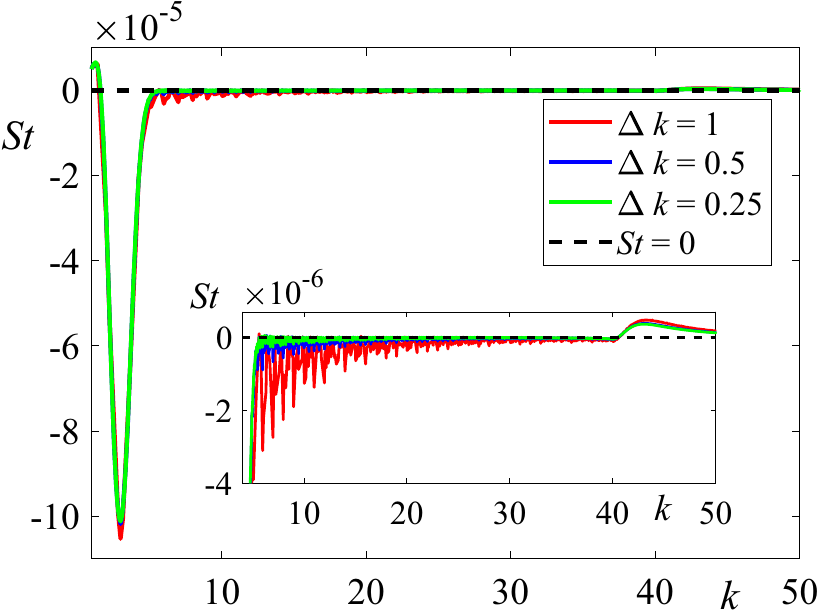}
		
	\end{minipage}
	\hfill
	\begin{minipage}{0.475\textwidth}
		\centering
		\includegraphics[width=\linewidth]{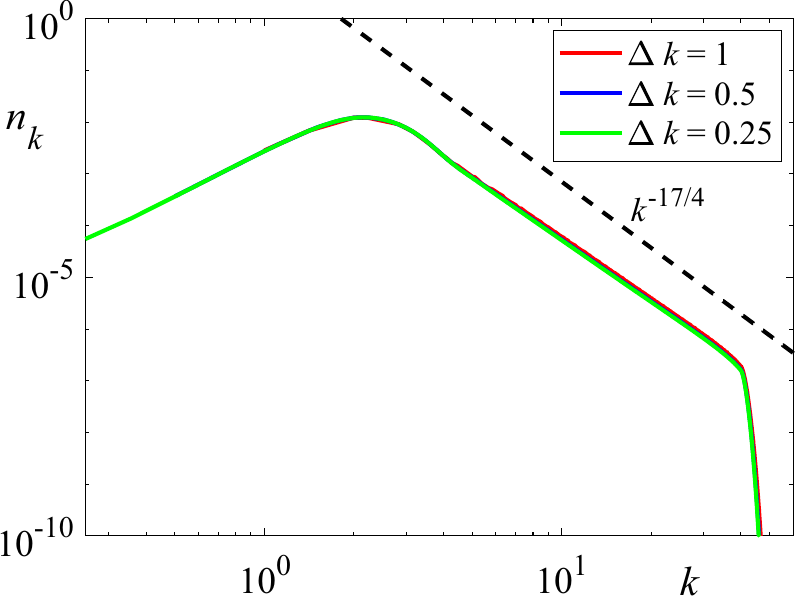}
	\end{minipage}

	\caption{(a) The collision integral $St$ averaged over the angle in Fourier space for different integration steps. The inset shows the collision integral on an enlarged scale. (b) The wave action spectrum at time $t=500$, calculated for various integration steps in $k$.}
	\label{fig9}
\end{figure}

The exact solution (\ref{KZ}) was obtained under the assumption of stationary energy transfer along the scales $n_t=0$. This condition immediately leads to the requirement that the collision integral is zero $St=0$ for all $k$. Thus, calculating the collision integral in the stationary mode can be a good test of the proximity of the numerical solution of equation (\ref{kin2}) to the exact solution (\ref{KZ}). Figure~\ref{fig8} shows the calculated collision integral for the wave action at time $t=500$ for various values of the integration step $\Delta k =1$, $\Delta k =0.5$ and $\Delta k =0.25$. It can be seen that the collision integral becomes zero almost throughout the entire range of wavenumbers, except for the large‑scale region where the energy pumping is concentrated. In this region, the integral 
$St$ is negative, which physically corresponds to energy outflow. Note also that for the coarsest grid of wavenumbers $\Delta k=1$, the collision integral in the region of small $k$ deviates most significantly from zero. As the grid step decreases from $\Delta k=1$ to $\Delta k=0.25$, the distribution of $St$ becomes completely isotropic and smooth. Figure~\ref{fig9} (a) shows the angle‑averaged collision integrals corresponding to Figure~\ref{fig8}. Here we also see that in the pumping region the value of $St$ is negative, and as the wavenumbers increase, the collision integral tends to zero. The inset shows the collision integrals on an enlarged scale. The figure reveals fairly strong oscillations for the coarse grid $\Delta k=1$, which weaken as $\Delta k$ decreases. For the smallest grid spacing in $k$, the distribution of the integral $St$ is very narrowly concentrated around zero. Thus, as the integration step $\Delta k$ decreases, the numerical solution demonstrates good convergence to the Zakharov–Filonenko spectrum (\ref{KZ}), for which the collision integral is exactly equal to zero.
The noticeable deviation of the integral from zero in the region of large wavenumbers is associated with the effect of energy dissipation. For wavenumbers $k > k_d$, the integral $St$ is positive, i.e., wave energy is pumped into this region.

Figure~\ref{fig9}~(b) shows the corresponding distributions of wave action at the same moment in time $t=500$ for various $\Delta k$. Overall, all three series of calculations show a similar result: the computed spectra are close to the Zakharov–Filonenko spectrum $k^{-17/4}$. The inertial interval region amounted to about one decade. The calculations for the step $\Delta k=0.5$ and $\Delta k=0.25$ are almost indistinguishable. The calculation result for the coarsest grid $\Delta k=1$ deviates noticeably from the two calculation series with a smaller step. This deviation is explained by the poorer convergence of the calculated collision integral $St$ for $\Delta k=1$, which is observed in the insert to Figure~\ref{fig9}~(a).

\section{Estimation of the Kolmogorov–Zakharov constant}
 
The most important test of the correctness of the developed numerical code is the calculation of the dimensionless Kolmogorov–Zakharov constant, which is part of the Zakharov–Filonenko spectrum (\ref{KZ}). The initial estimate of this value obtained in \cite{PZ} was corrected in a recent work \cite{Pan1}. According to \cite{Pan1}, the value of the Kolmogorov–Zakharov constant is as follows:
\begin{equation}\label{Ckz}
	C_0=6.97.	
\end{equation}
To numerically estimate the Kolmogorov–Zakharov constant, we will use a nonlinear regression procedure to find the key parameters: the coefficient and the exponent of the wave action spectrum. To do this, we will approximate the numerical data with a power‑law dependence:
\begin{equation}\label{Nlr}n({\bf k})= C_k k^{-\alpha},\end{equation}
where $C_k$ and $\alpha$ will be determined numerically. To calculate $C_k$ and $\alpha$, the MATLAB function ``fitnlm'' was used, which employs the Levenberg-Marquardt method (a generalization of gradient descent). The estimate (\ref{Nlr}) is constructed in the inertial range of wavenumbers, when the power-law dependence of the spectrum has clearly formed. For the most accurate estimate using the power-law model (\ref{Nlr}), the range of wavenumbers was selected in such a way that the collision integral $St$ shown in Figure~\ref{fig9}~(a) best coincided with zero. This range is selected from the high-frequency region and amounted to $26\leq k\leq37$. With this choice of the $k$-range, the error in determining $C_k$ and $\alpha$ is minimal. 
The calculation of the model parameters $C_k$ and $\alpha$ is carried out for the third series of calculations with the smallest integration step $\Delta k=0.25$.
We adapted the numerical code so that the estimate (\ref{Nlr}) was constructed at each point in time. It is clear that at the very beginning, the approximation (\ref{Nlr}) is not correct but formally we can use it to demonstrate the transition to the steady state.

\begin{figure}[h]
		\includegraphics[width=.5\linewidth]{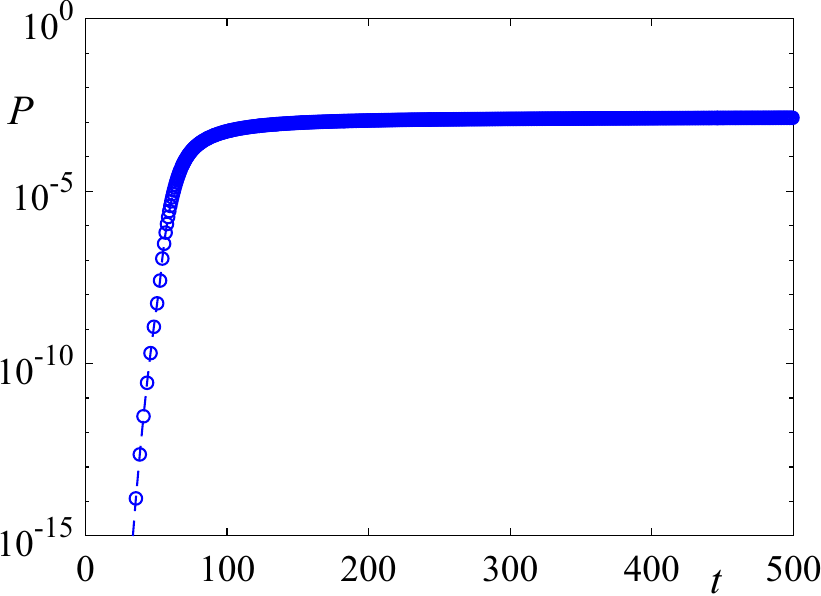}
		\caption{The evolution of the energy dissipation flux $P$ within the framework of equation (\ref{kin2}).}
		\label{fig10}
	\end{figure}

To numerically estimate the Kolmogorov–Zakharov constant, it is necessary to calculate the energy dissipation flux $P$ at each point in time. The value of $P$ can be estimated using the formula \begin{equation}\label{flux}P(t)=\frac{1}{4 \pi^2}\int \gamma_k \omega_k n({\bf k})d {\bf k}, \end{equation} where $\gamma_k$ is the viscosity operator defined earlier. Figure~\ref{fig10} shows the calculated dependence of the energy flux on time. Figure~\ref{fig10} is in good agreement with Figure~\ref{fig6}. The transition to the steady state is clearly visible at time $t\approx 150$. The value of the energy flux in the steady state is estimated as $P\approx 8.75 \cdot 10^{-4}$.
	
\begin{figure}[h]
	\centering
	
	\begin{minipage}{0.475\textwidth}
		\centering
		\includegraphics[width=\linewidth]{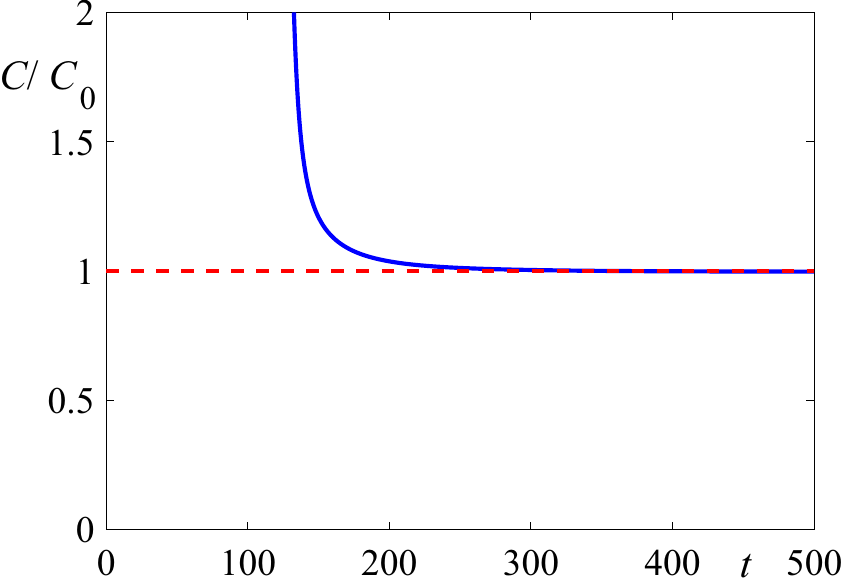}
		
	\end{minipage}
	\hfill
	\begin{minipage}{0.475\textwidth}
		\centering
		\includegraphics[width=\linewidth]{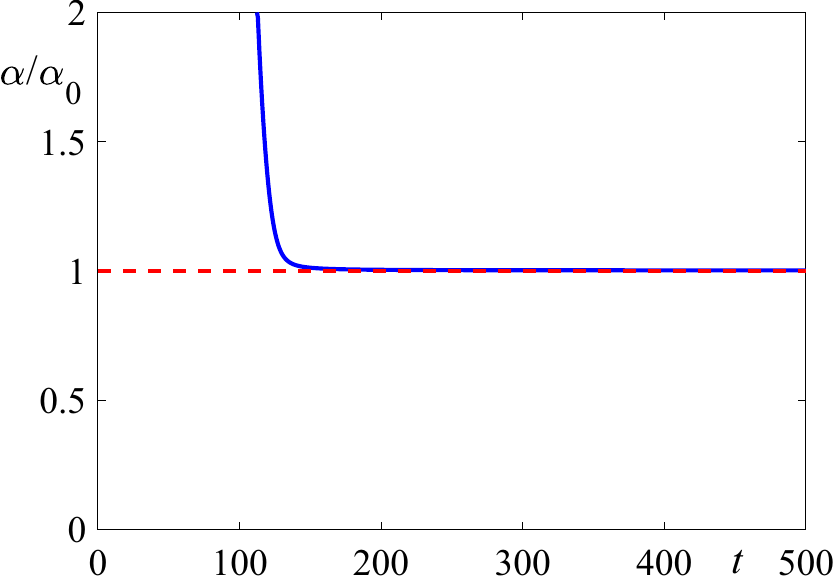}
	\end{minipage}

	\caption{(a) The ratio of the calculated Kolmogorov–Zakharov constant to the analytical value $C_0=6.97$ (\ref{Ckz}), and (b) the ratio of the calculated exponent to the exact value $\alpha_0=4.25$, obtained for a series of calculations with the step $\Delta k=0.25$.}
	\label{fig11}
\end{figure}

Using the energy flux $P$ and the spectral coefficient $C_k$ obtained via nonlinear regression from the model (\ref{Nlr}), we calculate the dimensionless Kolmogorov-Zakharov constant as $C = C_k / 2\pi P^{1/2}$. Figure~\ref{fig11} shows estimates for the dimensionless Kolmogorov-Zakharov constant and the wave action spectrum exponent measured relative to the exact values: $C_0=6.97$ and $\alpha_0=4.25$. From the figure, it can be seen that the estimates for the key parameters of the spectrum converge to constant values synchronously with the system transition to a steady state. The final estimates for the Kolmogorov–Zakharov constant and the wave action spectrum exponent obtained using the nonlinear regression method are:
 \begin{equation}\label{param} C=6.95\pm0.05, \qquad \alpha=4.264\pm 0.003.			
\end{equation} 	
with a very small root mean square error of $6.92\cdot 10^{-9}$. The estimate for the spectrum coefficient based on the nonlinear regression model (\ref{Nlr}) turned out to be as follows: $C_k=1.29\pm 0.01$. Thus, in the steady state, the calculated values of the constant $C$ and the spectral index $\alpha$ agree with the exact values $C_0$ and $\alpha_0$ with very high accuracy (the difference does not exceed one percent for $C_0$ and is about 1$\%$ for $\alpha_0$). It is very important that the obtained estimates of $C$ and $\alpha$ tend to the exact values $C_0$ and $\alpha_0$ simultaneously, see Fig.~\ref{fig11}.
Estimating the parameters $C$ and $\alpha$ on a coarser grid with $\Delta k=0.5$ and $\Delta k=1$ yields weaker convergence to $C_0$ and $\alpha_0$ than (\ref{param}). For brevity, we do not present the same full analysis here for the coarse grid in $k$, but we note that the error in estimating the turbulence spectrum exponent can reach up to 5$\%$ with the maximum step $\Delta k=1$.

\section{Conclusion}
In this work, a new numerical algorithm has been developed for solving the kinetic equation describing the evolution of an ensemble of weakly nonlinear capillary waves. The model is based on calculating the collision integral along the resonant three-wave interaction curve. The resonant curves are calculated using the marching squares method. A rectangular grid of wave vectors with a fixed step size is used; the step size can be chosen arbitrarily. With this choice of grid, it is possible to directly compare the data from the numerical solution of the kinetic equation with the results of direct numerical modeling within the framework of the initial dynamic variables and with experimental data, since they most often use a uniform rectangular grid of wavenumbers. To find the values of the wave action $n({\bf k})$ on the resonance curve, linear interpolation is used (initially, $n({\bf k})$ is defined only at the nodes of the square grid of wavenumbers).   Using the example of a localized Gaussian perturbation of the wave action, we show that in the case of decaying turbulence, the calculated collision integral $St$ converges to a smooth solution as the integration step $\Delta k$ decreases.

To model steady capillary turbulence, terms responsible for large‑scale pumping and small‑scale energy dissipation are added to the kinetic equation.
The numerical integration of conservative terms in time is based on the Runge–Kutta–Fehlberg method of 4/5 order with an adaptive time step. The calculation of energy pumping and dissipation is performed using the Strang splitting method for physical processes, which, together with the adaptive time step $dt$, allows for high‑speed computations. The calculation results show that the system with pumping and dissipation quickly transitions to a dynamic equilibrium mode corresponding to the steady‑state Kolmogorov–Zakharov solution for the direct energy cascade. The developed computational model accurately reproduces the Zakharov–Filonenko spectrum with a Kolmogorov–Zakharov constant close to the exact value $C_0=6.97$. This is the first independent confirmation of the result from the work \cite{Pan1}, in which the value of the constant $C_0$ was adjusted (an earlier estimate $C_0=9.85$ was obtained in \cite{PZ}). The results are, on the whole, consistent with recent work \cite{kin_new} that proposes an algorithm for solving the kinetic equation in the absence of both pumping and energy dissipation, and complement it.

It is important to note that for the distributions $n({\bf k})$ obtained in the steady state, the calculated collision integral tends to zero in the inertial interval of wavenumbers. The deviations of $St$ from zero decrease as the grid spacing of the wave vectors $\Delta k$ decreases in the turbulent mode of motion. Thus, the developed algorithm has demonstrated the convergence of the method. It is important that the developed computational code can be used to model more complex problems with anisotropic and time‑dependent energy pumping distributions.

\section*{Funding}
This work was funded by Russian Science Foundation grant No 25-72-31023.

\section*{Acknowledgement}
	
The work was accomplished using the computational resources of the Computational Engineering Laboratory at the Skolkovo Institute of Science and Technology.
	
\section*{Conflict of interest}
The authors of this work declare that they have no conflict of interest.

\end{document}